\documentclass[11pt]{article}
\usepackage[letterpaper,margin=1.02in]{geometry}
\usepackage{amsmath,amssymb,amsthm,mathtools}
\usepackage{microtype}
\usepackage[authoryear,round]{natbib}
\usepackage{pgfplots}
\pgfplotsset{compat=1.17}
\usepackage{xcolor}
\definecolor{inkblue}{HTML}{235775}
\definecolor{plum}{HTML}{8A3659}
\definecolor{teal}{HTML}{14766F}
\usepackage[colorlinks=true,linkcolor=inkblue,citecolor=inkblue,urlcolor=inkblue]{hyperref}
\hypersetup{pdftitle={Why ARL control (by itself) is meaningless in sequential change detection},pdfauthor={Aaditya Ramdas}}
\newtheorem{theorem}{Theorem}[section]
\newtheorem{proposition}[theorem]{Proposition}

\theoremstyle{definition}
\newtheorem{definition}[theorem]{Definition}
\theoremstyle{plain}
\newcommand{\E}{\mathbb E}
\newcommand{\ind}{\mathbf 1}
\newcommand{\cP}{\mathcal P}
\newcommand{\cF}{\mathcal F}
\newcommand{\cD}{\mathcal D}
\newcommand{\Geom}{\mathrm{Geom}}
\newcommand{\esssup}{\operatorname*{ess\,sup}}
\newcommand{\tv}{\mathrm{TV}}
\newcommand{\doi}[2]{\href{https://doi.org/#1}{#2}}
\title{\bfseries Why ARL control (alone) can be meaningless\\ in sequential change detection, and a fix}
\author{Aaditya Ramdas\\[-1pt]\small Department of Statistics, Stanford University\\
\texttt{aramdas@stanford.edu}}
\date{December 10, 2026}
\begin{document}
\maketitle
\begin{abstract}
Barnard, Mei, Tartakovsky and many others have warned that the average run length (ARL) to false alarm gives an incomplete account of a sequential change detector. Nevertheless, new methods continue to be calibrated solely by their ARL. We give an paradoxical example showing that ARL control by itself can be completely meaningless as evidence of a change. We construct a countable class \(\cP\) of iid pre-change distributions and a single iid post-change distribution \(Q\), and for any \(b\ge2\), we construct a detector that has ARL exactly \(b\) under every $P$ and worst-case expected detection delay equal to two. This would ordinarily suggest that the change must be huge and extremely easy to detect. However, at every sample size \(m\), \(Q^{\otimes m}\) lies in the total-variation closure of the convex hull of \(\{P^{\otimes m}:P\in\cP\}\), and so no batch or sequential test can distinguish \(Q\) from \(\cP\) with power exceeding its size. 
(The detector balances a large probability of  early false alarms and a small probability of a late alarm.)
Following Yakir, we advocate supplementing ARL control with the fixed-horizon inequality (FHI): \(P^\infty(T\le n)\le n/b\) for every \(P\in\cP\) and every \(n\), as holds for a geometric run length of mean \(b\). 
Classical likelihood-ratio CUSUM and Shiryaev--Roberts procedures, as well as all e-detectors, already control both ARL and FHI. We show that the stopping times controlling ARL and FHI are precisely the boundary crossing times of a larger class of new processes that we call \emph{moderate e-detectors}.
\end{abstract}

\section{Introduction}

In sequential change detection, observations \(X_1,X_2,\ldots\) arrive one at a time. We wish to raise an alarm soon after their distribution changes, while limiting false alarms as long as the pre-change law persists. To make these two objectives precise, let \(\cP\) be a class of possible pre-change laws and \(Q\) a specified post-change law on the same observation space. If no change occurs, the observations are iid from some \(P\in\cP\), and we write \(P^\infty\) for their joint law. If the first post-change observation occurs at time \(\nu\ge1\), the observations are independent and their joint law is
\[
               P_\nu^{P,Q}=P^{\otimes(\nu-1)}\otimes Q^\infty .
\]
The changepoint \(\nu\) is unknown. An alarm time \(T\in\{1,2,\ldots\}\cup\{\infty\}\) is a stopping time for \(\cF_t=\sigma(X_1,\ldots,X_t)\), with \(\cF_0\) trivial. Thus the decision to stop by time \(t\) uses only the first \(t\) observations. Independent randomization, when used, can be included in the observations.

\paragraph{Average run length and detection delay.}
Under \(P^\infty\), every alarm is a false alarm. The \emph{average run length to false alarm} under \(P\) and the class of procedures with ARL control at scale \(b\ge1\) are
\[
   \operatorname{ARL}_P(T):=\E_{P^\infty}T,\qquad
   \mathcal A_b:=\bigl\{T:\inf_{P\in\cP}\operatorname{ARL}_P(T)\ge b\bigr\}.
\]
When the same procedure is restarted on fresh iid observations after each false alarm, a finite \(\operatorname{ARL}_P(T)\) is also the mean number of observations between consecutive alarms. The infimum requires this protection for each possible pre-change law.

For the second objective we use the worst-case expected delay of \citet{lorden}, taking a further supremum over the pre-change class:
\begin{equation}\label{eq:delay}
 \cD_Q(T):=\sup_{P\in\cP}\sup_{\nu\ge1}\ \esssup\
   \E_\nu^{P,Q}\!\left[(T-\nu+1)^+\mid\cF_{\nu-1}\right].
\end{equation}
Here \(x^+=\max(x,0)\). On a run still under observation at time \(\nu\), \(T-\nu+1\) counts the post-change observations up to and including the alarm. An alarm on the first post-change observation gives delay one. On a run that ended before the change, the positive part assigns delay zero. Conditioning on \(\cF_{\nu-1}\) fixes the monitor's history immediately before the change. The essential supremum is the smallest upper bound on that conditional mean that holds for almost every such history under \(P\). Taking the two remaining suprema requires the bound to hold for every changepoint and every pre-change law. In particular \(\cD_Q(T)\ge\E_{Q^\infty}T\), by considering an immediate change.

The usual minimax problem is to minimize \(\cD_Q(T)\) over \(T\in\mathcal A_b\). A procedure with ARL at least 1,000 and worst-case delay two would appear to distinguish a change within two observations on average, even at the least favorable change time and after the least favorable surviving history. How much evidence of a change do these two numbers actually provide? This paper argues: not much.

\paragraph{Why look beyond the mean?}\label{sec:history}
The question dates to the work of \citet{barnard}. In the discussion of his paper, W.~D.~Ewan drew attention to the danger of ignoring the run-length distribution and P.~G.~Moore suggested comparing its percentiles \citep[pp.~265--267]{barnarddiscussion}. \citet{margavio} compared charts with the same in-control ARL of 500 and different alarm hazards, and showed how to choose boundaries for a constant hazard. \citet{zacks} illustrated the information provided by the probability of a false alarm before a specified changepoint, and \citet{kuhn} studied calibration at a fixed operational deadline. In quickest detection, \citet[eq.~(4)]{lorden} bounded the probability of a false alarm in a prescribed interval for a restarted procedure. \citet[Sec.~II.B]{lai}, \citet{tart2005} and \citet{siegmundyakir} studied local restrictions. In particular, Tartakovsky required control of the probability of an alarm in the next window conditional on survival, uniformly over its starting time.

\citet{mei} exhibited detectors with finite delay and infinite ARL under a pre-change mixture in which a shared latent parameter induces dependence. In the ensuing discussion, \citet[Sec.~4]{pollak2008} proposed examining the maximal conditional alarm probability. \citet[pp.~408--409]{yakir} singled out control from the start of monitoring. In a Gaussian model with unknown baseline, he derived \(P_\infty(T\le n)\le n/b\) for his Shiryaev--Roberts rule and, immediately afterwards, required competing procedures to satisfy that same inequality. There are also good reasons why the ARL is informative for familiar charts. Their normalized run lengths can be approximately exponential at high thresholds \citep{tart2008,pollaktart,tnb}. This is a property of the procedure and its pre-change law.

\paragraph{ARL remains a design criterion.}
Despite past warnings, research has continued to only benchmark the ARL.
\citet[Sec.~2.3]{liadaptive} chooses the threshold of an adaptive nonparametric chart by simulating run lengths at ARL targets from 200 to 1,000. \citet[Sec.~2.3]{wangwuqiu} choose limits for count-dispersion charts by bootstrapping until the mean run length matches the target within tolerance. \citet[Sec.~3]{adammer} likewise calibrate their spatial ordinal-pattern charts to a mean run length of 370 under an iid pre-change model. These calibrations only control the ARL. Other authors have published the probabilities needed to see how much the ARL can conceal. For a distribution-free precedence chart with ARL 510.8, \citet[Table~3(a)]{precedence} report a probability of 0.073 of a false alarm by the tenth monitoring subgroup; at target ARL of 500, Yakir's inequality would only allow 0.020. For a Savage rank chart with simulated ARL 502.5, \citet[Tables~2--3]{mukherjee} report that 56.4\% of runs signaled within 25 subgroups, against a bound of 5\%. 
In the one-sided signed-rank chart of \citet[eq.~(8), Table~1 and Sec.~5]{pawar}, take subgroups of five, upper limit 15 and run parameter \(L=1\). A subgroup is marked exactly when all five observations exceed the known center. Under a continuous symmetric iid pre-change law this has probability \(p=1/32\). The rule signals on two consecutive marks and initializes time zero with a mark. Its exact ARL is \(p^{-2}=1{,}024\), as tabulated, while its probability of signaling on the first subgroup is \(p=1/32\), which is 32 times Yakir's allowance.

\paragraph{Our criticism stems from the following paradoxical example.}
In our example, the pre-change laws  are \(\{P^\infty:P\in\cP\}\), where $\cP$ is countable, and the alternative is \(Q^\infty\), so the behavior is not due to temporal dependence. 
These laws are chosen so that every batch or sequential level-\(\alpha\) test has power at most \(\alpha\). This is because at each finite sample size, mixtures of iid pre-change experiments approximate the post-change experiment arbitrarily well. 

However, for every \(b\ge2\), there is a detector with ARL exactly \(b\) under each pre-change law and worst-case expected delay exactly two. The surprise is that one can apparently detect a change within two observations when one cannot design a test that distinguishes the same two hypotheses (equivalent to the changepoint supplied in advance at time zero). 

We briefly explain how this happens.
At \(b=1{,}000\), under one pre-change law a branch taken with probability \(15/16\) has mean run length two. The remaining branch has mean run length 15,970. Their weighted mean is exactly 1,000. Under other pre-change laws the probability of a false alarm by observation ten exceeds \(99.9\%\). But all alarms before the change contribute zero delay in \eqref{eq:delay}. On surviving histories, the expected post-change delay really is two. 
The difficulty is that on the common branch the detector also takes only two observations on average to signal when the pre-change law persists.

\paragraph{What we advocate: a fixed-horizon geometric inequality.}
Following Yakir, we advocate requiring both ARL at least \(b\) and also \(P^\infty(T\le n)\le n/b\) for every \(P\in\cP\) and every deterministic \(n\). A geometric clock of mean \(b\) has this property. The guarantee permits many other run-length distributions, and it already holds for classical CUSUM, Shiryaev--Roberts and e-detector rules at their nominal thresholds. At \(b=1{,}000\), it bounds the probability of a false alarm in the first ten observations by \(1\%\). Adding it raises the infimum delay in our example from two to 500.5. At each specified \(b\), we prove that the alarms meeting both requirements are exactly the level-\(b\) crossings of certain processes that we call \emph{moderate e-detectors}.

Section~\ref{sec:example} establishes the testing impossibility and the optimal delay under ARL alone. Section~\ref{sec:fhi} gives the sharp delay bound when early alarms are controlled, and Section~\ref{sec:ohi} gives the corresponding bound for a data-dependent monitoring horizon. Section~\ref{sec:representation} proves the representation by moderate e-detectors. Sections~\ref{sec:growth-delay} and~\ref{sec:martingales} compare their detection delays and martingale representations with those of strong e-detectors. Section~\ref{sec:charts} uses this perspective to construct detectors, and Section~\ref{sec:practice} discusses how to establish a false-alarm guarantee over a nonparametric pre-change class.

\section{A powerless testing problem with  detection delay two}\label{sec:example}

\begin{theorem}\label{thm:paradox}
There is a countable iid pre-change class \(\cP=\{P_k:k\ge1\}\) and a single post-change law \(Q\) with the following properties.
\begin{enumerate}
\item For each \(m\ge1\), \(Q^{\otimes m}\) belongs to the total-variation closure of \(\operatorname{conv}\{P_k^{\otimes m}:k\ge1\}\). At every level \(\alpha\in[0,1]\), the largest achievable power is \(\alpha\) for both fixed-sample tests and sequential tests.
\item For every \(b\ge2\) there is an alarm \(T_b\) for which
\begin{equation}\label{eq:exact}
 \E_{P_k^\infty}T_b=b\quad(k\ge1),\qquad
 \cD_Q(T_b)=2,\qquad
 \inf_{k\ge1}P_k^\infty(T_b=1)\ge\tfrac14 .
\end{equation}
Under an immediate change \(T_b\sim\Geom(1/2)\), with support starting at one. For every \(n\), \(\sup_kP_k^\infty(T_b\le n)=1-2^{-n}\).
\end{enumerate}
\end{theorem}
The rest of this section contains the proof, which also shows that at every target \(b\ge1\), the optimal delay among all ARL-valid alarms is
\(
                  \inf_{T\in\mathcal A_b}\cD_Q(T)=\min(b,2).
\)

\paragraph{The experiment.}
Think of each observation as a row of bits. Under \(Q\), all bits are independent fair coin tosses. Under \(P_k\), the \(k\)th bit is always one and the remaining bits are independent and fair. Write \(B_{t,j}\) for bit \(j\) in row \(t\). Each row also contains two independent uniforms \(U_t,V_t\), independent of the bits under all laws. 

Equivalently, the data can be represented by a single real number in \([0,1]\). Under \(Q\) take a uniform real number, partition its binary digits into three infinite subsequences for the monitored bits and the two uniforms, and under \(P_k\) condition the \(k\)th monitored bit to be one. Dyadic rationals have probability zero under every law. In particular, the one-observation laws have densities bounded by two relative to Lebesgue measure in this representation. 

Observe the following: if the null was only $P_k$, then alarming on observing the first zero in coordinate \(k\) would give a size-zero, power-one test of \(P_k\) against \(Q\).

\paragraph{Why the unknown coordinate makes testing impossible.}
For a fixed sample size \(n\), let \(\overline P_{K,n}=K^{-1}\sum_{k=1}^K P_k^{\otimes n}\). Its density relative to \(Q^{\otimes n}\) is
\[
 \frac{1}{K}\sum_{k=1}^K 2^n\ind\{B_{1,k}=\cdots=B_{n,k}=1\}.
\]
Under \(Q^{\otimes n}\) the summands before division by \(K\) are independent, have mean one, and have variance \(2^n-1\). Cauchy--Schwarz gives
\begin{equation}\label{eq:tv}
 \left\|\overline P_{K,n}-Q^{\otimes n}\right\|_{\tv}
 \le \frac12\sqrt{\frac{2^n-1}{K}}\ \longrightarrow\ 0 .
\end{equation}
Consequently, for \emph{every} event \(A\in\cF_n\),
\begin{equation}\label{eq:transfer}
                    Q^\infty(A)\le\sup_kP_k^\infty(A).
\end{equation}
Apply this to \(\{\tau\le n\}\) and let \(n\to\infty\). Every test has power at most its size. Rejecting at time one exactly when \(U_1\le\alpha\) attains \(\alpha\). (The mixture in \eqref{eq:tv} is a proof device. Each null under which size and ARL are evaluated is an ordinary iid law.)

Closure at \emph{every} finite sample size matters. For \(\cP=\{\delta_0,\delta_1\}\) and $Q$ being a fair Bernoulli, $Q$ is already in the convex hull of $\cP$, but this is not true at larger sample sizes: we can alarm as soon as we observe both a zero and a one, and this gives a sequential test of size zero and power one.

\paragraph{How to obtain ARL \(b\) and delay two.}
Use \(U_1\) to select a coordinate \(J\), once, with \(\Pr(J=j)=w_j=2^{-j}\). For \(b\ge2\), put
\[
                        r_j=\frac{w_j}{b-2+2w_j}.
\]
At observation \(t\), inspecting bit \(J\), sound the alarm if
\[
 \big\{B_{t,J}=1,\ V_t\le r_J\big\}\quad\text{or}\quad
 \big\{B_{t,J}=0,\ V_t\le 1-r_J\big\}.
\]
Let \(T_b\) be the first alarm. On a fair bit the alarm probability is \(\tfrac12 r_j+\tfrac12(1-r_j)=\tfrac12\), for every selected coordinate. On a coordinate frozen at one it is \(r_j\). Thus under \(P_k\) the run length has the explicit survival function
\begin{equation}\label{eq:mixture}
 P_k^\infty(T_b>n)=(1-w_k)2^{-n}+w_k(1-r_k)^n .
\end{equation}
Summing gives \(2(1-w_k)+w_k/r_k=b\). The time-one alarm probability is \((1-w_k)/2+w_kr_k\ge1/4\). Since \(r_k\le1/2\) and \(w_k\to0\), taking the infimum over \(k\) in \eqref{eq:mixture} gives \(2^{-n}\). After any change, conditional on any surviving history and the chosen coordinate, the future alarm indicators are independent fair Bernoulli variables. The remaining delay is therefore geometric of mean two. This applies also to \(\nu=1\) by conditioning on \(J\).

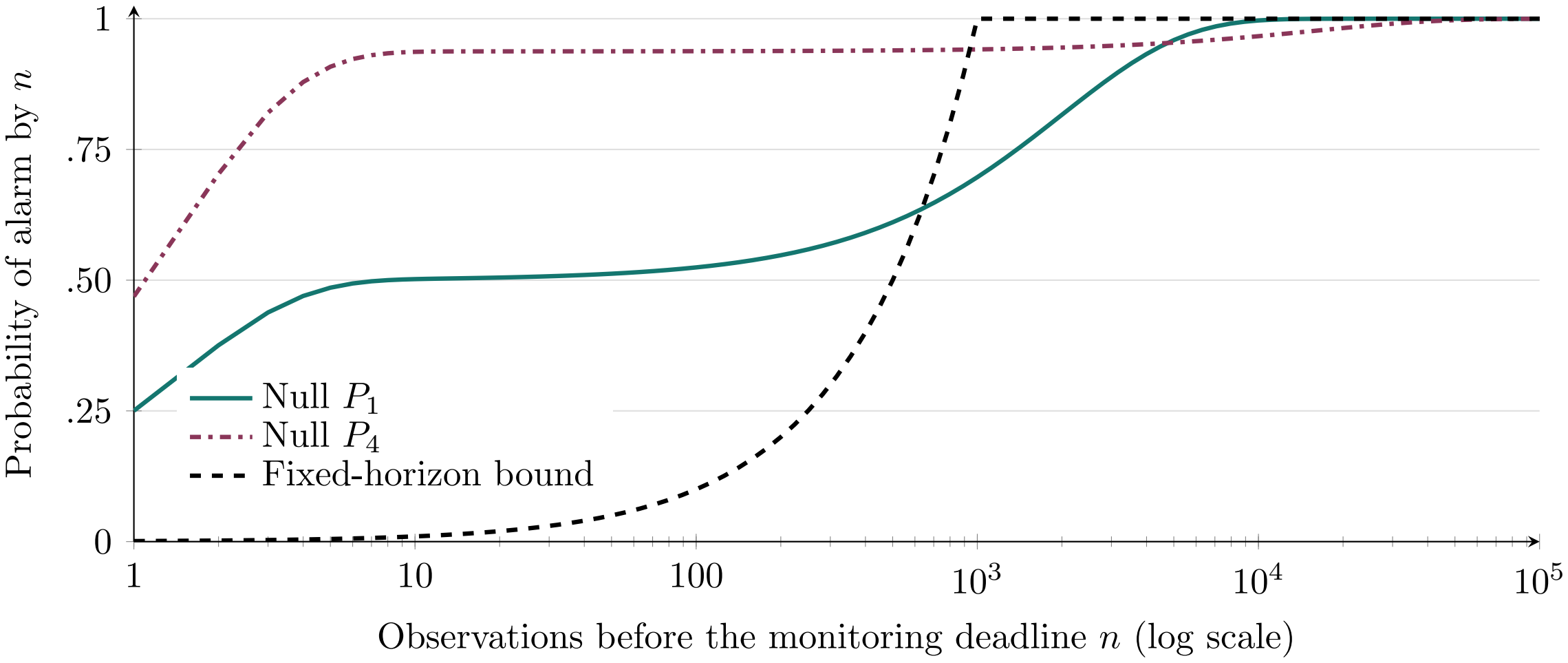
\begin{figure}[tbp]
\centering
\begin{tikzpicture}
\begin{semilogxaxis}[
 width=.92\linewidth,height=2.65in, xmin=1,xmax=100000,ymin=0,ymax=1.025,
 xlabel={Observations before the monitoring deadline \(n\) (log scale)},
 ylabel={Probability of alarm by \(n\)},
 xtick={1,10,100,1000,10000,100000},
 xticklabels={1,10,100,\(10^3\),\(10^4\),\(10^5\)},
 ytick={0,.25,.5,.75,1},yticklabels={0,.25,.50,.75,1},
 tick align=outside,axis lines=left,ymajorgrids=true,grid style={black!12},
 tick label style={font=\small},label style={font=\small},
 legend style={at={(.03,.065)},anchor=south west,draw=none,fill=white,
 font=\small,cells={anchor=west},row sep=-2pt},legend cell align=left]
\addplot[teal,very thick,solid] coordinates {(1,0.2502503) (2,0.3755004) (3,0.4382504) (4,0.4697502) (5,0.4856250) (6,0.4936871) (7,0.4978429) (8,0.5000454) (9,0.5012712) (10,0.5020086) (11,0.5025017) (12,0.5028727) (13,0.5031825) (14,0.5034616) (15,0.5037254) (16,0.5039814) (17,0.5042334) (18,0.5044835) (19,0.5047324) (20,0.5049808) (21,0.5052288) (22,0.5054765) (23,0.5057241) (24,0.5059715) (25,0.5062188) (28,0.5069599) (32,0.5079462) (35,0.5086846) (40,0.5099129) (45,0.5111381) (50,0.5123603) (56,0.5138229) (63,0.5155236) (71,0.5174601) (79,0.5193888) (89,0.5217888) (100,0.5244151) (112,0.5272636) (126,0.5305653) (141,0.5340772) (158,0.5380257) (178,0.5426282) (200,0.5476379) (224,0.5530405) (251,0.5590414) (282,0.5658320) (316,0.5731595) (355,0.5814125) (398,0.5903271) (447,0.6002544) (501,0.6109163) (562,0.6226186) (631,0.6354320) (708,0.6492180) (794,0.6640000) (891,0.6799265) (1000,0.6969244) (1122,0.7148812) (1259,0.7337807) (1413,0.7535340) (1585,0.7738686) (1778,0.7946953) (1995,0.8158299) (2239,0.8370070) (2512,0.8578282) (2818,0.8780215) (3162,0.8973188) (3548,0.9153616) (3981,0.9318564) (4467,0.9465732) (5012,0.9593308) (5623,0.9700482) (6310,0.9787648) (7079,0.9855502) (7943,0.9906241) (8913,0.9942308) (10000,0.9966520) (11220,0.9981823) (12589,0.9990840) (14125,0.9995755) (15849,0.9998209) (17783,0.9999320) (19953,0.9999770) (22387,0.9999932) (25119,0.9999983) (28184,0.9999996) (31623,0.9999999) (35481,1.0000000) (39811,1.0000000) (44668,1.0000000) (50119,1.0000000) (56234,1.0000000) (63096,1.0000000) (70795,1.0000000) (79433,1.0000000) (89125,1.0000000) (100000,1.0000000)};
\addlegendentry{Null \(P_1\)}
\addplot[plum,very thick,dashdotted] coordinates {(1,0.4687539) (2,0.7031328) (3,0.8203242) (4,0.8789219) (5,0.9082227) (6,0.9228750) (7,0.9302032) (8,0.9338692) (9,0.9357042) (10,0.9366236) (11,0.9370853) (12,0.9373181) (13,0.9374364) (14,0.9374975) (15,0.9375301) (16,0.9375483) (17,0.9375593) (18,0.9375668) (19,0.9375725) (20,0.9375773) (21,0.9375817) (22,0.9375858) (23,0.9375898) (24,0.9375938) (25,0.9375977) (28,0.9376095) (32,0.9376251) (35,0.9376368) (40,0.9376564) (45,0.9376759) (50,0.9376954) (56,0.9377188) (63,0.9377461) (71,0.9377773) (79,0.9378084) (89,0.9378474) (100,0.9378901) (112,0.9379368) (126,0.9379912) (141,0.9380494) (158,0.9381153) (178,0.9381928) (200,0.9382779) (224,0.9383706) (251,0.9384747) (282,0.9385940) (316,0.9387246) (355,0.9388740) (398,0.9390384) (447,0.9392252) (501,0.9394303) (562,0.9396613) (631,0.9399214) (708,0.9402104) (794,0.9405315) (891,0.9408916) (1000,0.9412937) (1122,0.9417405) (1259,0.9422381) (1413,0.9427925) (1585,0.9434053) (1778,0.9440852) (1995,0.9448398) (2239,0.9456762) (2512,0.9465970) (2818,0.9476106) (3162,0.9487270) (3548,0.9499515) (3981,0.9512903) (4467,0.9527503) (5012,0.9543356) (5623,0.9560498) (6310,0.9579004) (7079,0.9598796) (7943,0.9619926) (8913,0.9642325) (10000,0.9665861) (11220,0.9690437) (12589,0.9715869) (14125,0.9741924) (15849,0.9768334) (17783,0.9794758) (19953,0.9820835) (22387,0.9846163) (25119,0.9870353) (28184,0.9892994) (31623,0.9913725) (35481,0.9932241) (39811,0.9948333) (44668,0.9961883) (50119,0.9972905) (56234,0.9981525) (63096,0.9987978) (70795,0.9992577) (79433,0.9995678) (89125,0.9997644) (100000,0.9998808)};
\addlegendentry{Null \(P_4\)}
\addplot[black,very thick,dashed] coordinates {(1,0.0010000) (2,0.0020000) (3,0.0030000) (4,0.0040000) (5,0.0050000) (6,0.0060000) (7,0.0070000) (8,0.0080000) (9,0.0090000) (10,0.0100000) (11,0.0110000) (12,0.0120000) (13,0.0130000) (14,0.0140000) (15,0.0150000) (16,0.0160000) (17,0.0170000) (18,0.0180000) (19,0.0190000) (20,0.0200000) (21,0.0210000) (22,0.0220000) (23,0.0230000) (24,0.0240000) (25,0.0250000) (28,0.0280000) (32,0.0320000) (35,0.0350000) (40,0.0400000) (45,0.0450000) (50,0.0500000) (56,0.0560000) (63,0.0630000) (71,0.0710000) (79,0.0790000) (89,0.0890000) (100,0.1000000) (112,0.1120000) (126,0.1260000) (141,0.1410000) (158,0.1580000) (178,0.1780000) (200,0.2000000) (224,0.2240000) (251,0.2510000) (282,0.2820000) (316,0.3160000) (355,0.3550000) (398,0.3980000) (447,0.4470000) (501,0.5010000) (562,0.5620000) (631,0.6310000) (708,0.7080000) (794,0.7940000) (891,0.8910000) (1000,1.0000000) (1122,1.0000000) (1259,1.0000000) (1413,1.0000000) (1585,1.0000000) (1778,1.0000000) (1995,1.0000000) (2239,1.0000000) (2512,1.0000000) (2818,1.0000000) (3162,1.0000000) (3548,1.0000000) (3981,1.0000000) (4467,1.0000000) (5012,1.0000000) (5623,1.0000000) (6310,1.0000000) (7079,1.0000000) (7943,1.0000000) (8913,1.0000000) (10000,1.0000000) (11220,1.0000000) (12589,1.0000000) (14125,1.0000000) (15849,1.0000000) (17783,1.0000000) (19953,1.0000000) (22387,1.0000000) (25119,1.0000000) (28184,1.0000000) (31623,1.0000000) (35481,1.0000000) (39811,1.0000000) (44668,1.0000000) (50119,1.0000000) (56234,1.0000000) (63096,1.0000000) (70795,1.0000000) (79433,1.0000000) (89125,1.0000000) (100000,1.0000000)};
\addlegendentry{Fixed-horizon bound}
\end{semilogxaxis}
\end{tikzpicture}
\caption{Both null run lengths have mean 1,000. The colored curves give the exact false-alarm probabilities from \eqref{eq:mixture}. By observation ten, \(P_1\) has signaled with probability \(0.502\) and \(P_4\) with probability \(0.937\). The dashed line is the proposed bound \(\min(n/1{,}000,1)\), which permits \(0.010\) at ten observations. Points at integer horizons are joined for readability.}
\label{fig:runlength}
\end{figure}

The rare event \(J=k\) accounts for \(w_k/r_k=b-2+2w_k\) observations in the null mean. Under \(P_4\) this branch occurs once in sixteen runs. At \(b=1{,}000\) its conditional mean length is 15,970. All remaining runs have conditional mean length two. Figure~\ref{fig:runlength} shows the resulting false-alarm probabilities.

\paragraph{Why two is minimax optimal.}
Suppose an arbitrary alarm has \(D=\cD_Q(T)<2\). Choose \(m\) such that \(a_m=\sum_{\ell=0}^m2^{-\ell}>D\). For every \(k\) and \(t\ge0\), we claim that on \(\{T>t\}\)
\begin{equation}\label{eq:block}
 P_k^\infty(T>t+m\mid\cF_t)\le \rho:=D/a_m<1\qquad\text{almost surely}.
\end{equation}
Indeed \(Q^{\otimes\ell}\ge 2^{-\ell}P_k^{\otimes\ell}\) as measures, by conditioning the next \(\ell\) entries of bit \(k\) to be one. At a change at \(t+1\), the conditional mean remaining delay on survival is the sum over \(\ell\ge0\) of the conditional probabilities of \(\{T>t+\ell\}\). Keeping the first \(m+1\) terms and using this measure inequality gives
\[
 D\ \ge\ \sum_{\ell=0}^m2^{-\ell}P_k^\infty(T>t+\ell\mid\cF_t)
       \ \ge\ a_m P_k^\infty(T>t+m\mid\cF_t).
\]
Iterating \eqref{eq:block} gives \(\sup_kP_k^\infty(T>jm)\le\rho^j\). Hence \(\epsilon_N:=\sup_k\E_{P_k^\infty}(T-N)^+\to0\). If \(T\in\mathcal A_b\), then \(\E_{P_k^\infty}(T\wedge N)\ge b-\epsilon_N\) for every \(k\). Average over \(k\le K\) and use \eqref{eq:tv} at the fixed horizon \(N\). We obtain \(\E_{Q^\infty}(T\wedge N)\ge b-\epsilon_N\), whence \(D\ge\E_{Q^\infty}T\ge b\). Thus any ARL-valid alarm has \(D\ge 2\) or \(D\ge b\). The construction above attains two for \(b\ge2\). For \(1\le b\le2\), stopping at the first \(V_t\le1/b\) attains \(b\). This proves Theorem~\ref{thm:paradox}. 

\paragraph{The role of the model.}
There is an identifiable obstruction to this example for a fixed regular simple pair. If \(Q\ll P\) and a rule has Lorden delay at most \(d\), choose an integer \(m>2d\). For almost every surviving history the \(Q^{\otimes m}\)-probability of stopping in the next \(m\) observations is at least \(1/2\) by Markov's inequality. For \(L=dQ^{\otimes m}/dP^{\otimes m}\), choose a finite \(K\) with \(Q^{\otimes m}(L>K)\le1/4\). Every such block event then has \(P^{\otimes m}\)-probability at least \(1/(4K)\), since \(Q^{\otimes m}(A)\le K P^{\otimes m}(A)+1/4\). Iterating gives \(\E_{P^\infty}T\le4Km\), uniformly over all rules with delay at most \(d\). In our experiment \(Q\) assigns probability \(1/2\) to a zero in coordinate \(k\), an event excluded by \(P_k\). 
Classical optimality results for specified simple pre- and post-change laws have their own force \citep{lorden,moustakides}. 
The example shows what can go wrong when the same criterion is carried into composite problems without checking the lower tail.

\section{The fixed-horizon inequality}\label{sec:fhi}

At a declared ARL scale \(b\ge1\), following \citet{yakir}, we propose requiring \(\inf_{P\in\cP}\E_{P^\infty}T\ge b\) together with
\begin{equation}\tag{FHI}\label{eq:fhi}
        \sup_{P\in\cP}P^\infty(T\le n)\ \le\ \frac nb
                  \qquad\text{for every integer } n\ge1 .
\end{equation}
The inequality matters for \(n<b\). It permits at most one percent of runs to signal within the first one percent of the nominal ARL. A geometric alarm clock of mean \(b\) satisfies it, since \(1-(1-1/b)^n\le n/b\). The right side of \eqref{eq:fhi} is linear and leaves the shape of the rest of the distribution free.

The fixed-horizon inequality alone already guarantees an ARL of at least \(b/2\) in \emph{every} problem. Under each pre-change law, summing the survival probabilities gives
\begin{equation}\label{eq:null-arl-fhi}
 \E_{P^\infty}T\ \ge\ \sum_{n=0}^\infty (1-n/b)^+
     \ =\ m-\frac{m(m-1)}{2b}\ \ge\ \frac b2,\qquad m=\lceil b\rceil .
\end{equation}
The last inequality follows by integrating \((1-x/b)^+\) over \(x\ge0\). The sum is sharp: the clock with CDF \(\min(n/b,1)\) at integer \(n\) attains it. For integer \(b\) this is a uniform clock on \(\{1,\ldots,b\}\), with mean \((b+1)/2\). Requiring ARL at least \(b\) therefore adds a genuine restriction. Conversely, Theorem~\ref{thm:paradox} shows that ARL alone permits frequent early alarms. The two guarantees should be stated at a common declared \(b\). A chart that establishes them at its raw threshold and has a larger actual ARL needs a separate argument to use that larger ARL in the denominator of \eqref{eq:fhi}.

The cost of the proposed restriction is thus calculable in our paradoxical example. Under ARL alone, raising the target from 100 to 1,000 leaves the optimal delay at two. Under ARL and \eqref{eq:fhi} together, the infimum delay increases from \(50.5\) to \(500.5\). The improvement over an uninformed mean-\(b\) geometric clock is at most a constant factor. A claim of detection in a bounded number of observations at arbitrarily large nominal ARL is ruled out.

\subsection{The optional-horizon inequality}\label{sec:ohi}

A user who plans to monitor for ten observations can use \eqref{eq:fhi} with \(n=10\). A user who decides whether to continue after seeing the first few observations is choosing a stopping time \(\sigma\). The \emph{optional-horizon inequality} at scale \(b\) \citep{universality} requires
\begin{equation}\tag{OHI}\label{eq:ohi}
 bP^\infty(T\le\sigma,\ T<\infty)\le \E_{P^\infty}\sigma
 \qquad\text{for every }P\in\cP\text{ and every stopping time }\sigma .
\end{equation}
The event on the left means that an alarm actually sounds while the user is monitoring. Deterministic \(\sigma=n\) gives \eqref{eq:fhi}. Taking \(\sigma=T\) gives \(\E_{P^\infty}T\ge b\) whenever the mean is finite, and an infinite mean already meets the bound. Thus the universal ARL lower bound increases from \(b/2\) under \eqref{eq:fhi} to the full \(b\) under \eqref{eq:ohi}. A geometric clock of mean \(b\) attains the latter bound. 
This still measures alarms from startup. 
A user joining at time \(s\) after observing silence may instead want a bound on \(P^\infty(T\le s+m\mid T>s)\). We discuss this option in Appendix~\ref{app:local}.

It suffices to verify \eqref{eq:ohi} for bounded horizons. Indeed, apply it at \(T\wedge\sigma\wedge n\) and let \(n\) increase. The alarm event increases to \(\{T\le\sigma,\ T<\infty\}\) and the right side increases to \(\E_{P^\infty}(T\wedge\sigma)\), giving the sharper bound
\begin{equation}\label{eq:ohi-stopped}
 bP^\infty(T\le\sigma,\ T<\infty)\le\E_{P^\infty}(T\wedge\sigma).
\end{equation}
In particular, at a deterministic deadline \(n\) the budget is now the expected time actually spent monitoring, \(\E_{P^\infty}(T\wedge n)\), which can be smaller than \(n\).



Thus at \(b=1{,}000\), the three optimal delay values in our paradoxical example are two under ARL alone, \(500.5\) under ARL and \eqref{eq:fhi}, and \(1{,}000\) under \eqref{eq:ohi}. Under optional-horizon control an alarm that ignores the data attains the optimum.

There is also an exact process interpretation \citep[Theorem~8.3]{universality}. At each specified \(b\), an alarm satisfies \eqref{eq:ohi} if and only if it is the level-\(b\) crossing of a \emph{strong e-detector}, a nonnegative adapted process \(D\) with \(D_0=0\) and \(\E_{P^\infty}D_\rho\le\E_{P^\infty}\rho\) at every stopping time \(\rho\). To see this, if \(T\) is such a crossing, apply strong validity at \(T\wedge\sigma\) for bounded \(\sigma\). Conversely, under \eqref{eq:ohi} the process \(D_t=b\ind\{T\le t\}\) satisfies the strong inequality at every integrable \(\rho\) and crosses \(b\) at \(T\). An infinite-mean stopping time imposes no further restriction.

\section{Moderate e-detectors}\label{sec:representation}

How does one construct a stopping time satisfying both the ARL requirement and \eqref{eq:fhi}? Working directly with stopping times makes even simple operations difficult. For instance, taking the earlier of two valid alarms can double the probability of a false alarm by a given deadline. We seek a class of processes whose level-\(b\) crossing times are exactly the stopping times satisfying both requirements. Given a nonnegative, real-valued adapted process \(M\) with \(M_0=0\), write \(T_a=T_a(M)=\inf\{t\ge1:M_t\ge a\}\), with \(\inf\varnothing=\infty\).

\begin{definition}[Moderate e-detector]\label{def:moderate}
We call \(M\) a \emph{moderate e-detector} for \(\cP\) if, for every pre-change law \(P\in\cP\), threshold \(a>0\), and deterministic integer \(n\ge1\),
\begin{equation}\label{eq:moderate}
  \sup_{\rho\le n\wedge T_a}\E_{P^\infty} M_\rho
       \;\le\; \min\{n,\E_{P^\infty}T_a\},
\end{equation}
where the supremum is over stopping times.
\end{definition}

Imagine monitoring until the alarm \(T_a\) or the deadline \(n\), whichever comes first. At any inspection time up to and including that point, the expected value of the process is bounded both by the deadline and by the mean time to the alarm under the pre-change law. The usual \emph{strong e-detector} satisfies \(\E_{P^\infty}M_\rho\le\E_{P^\infty}\rho\) at every stopping time \(\rho\). It is moderate because \(\rho\le n\wedge T_a\) implies \(\E_{P^\infty}\rho\le\min\{n,\E_{P^\infty}T_a\}\).

\begin{theorem}\label{thm:moderate-representation}
Fix \(b\ge1\). An alarm time \(T\) has ARL at least \(b\) under every pre-change law and satisfies \eqref{eq:fhi} at \(b\) if and only if \(T=T_b(M)\) for some moderate e-detector \(M\).
\end{theorem}
\begin{proof}
Fix \(P\in\cP\) and take expectations under \(P^\infty\). For a moderate e-detector, use \(a=b\) and \(\rho=T_b\wedge n\) in \eqref{eq:moderate} to get
\[
    bP^\infty(T_b\le n)\le\E M_{T_b\wedge n}\le\min\{n,\E T_b\}.
\]
The bound by \(n\) gives \eqref{eq:fhi}. If \(\E T_b<\infty\), letting \(n\) increase gives \(b\le\E T_b\). An infinite mean already meets the ARL requirement.

Conversely, suppose \(T\) satisfies both requirements and set \(M_t=b\ind\{T\le t\}\). Then \(T_b(M)=T\). For any \(\rho\le n\wedge T_a(M)\), we have \(\E M_\rho\le bP^\infty(T\le n)\le n\). For \(a\le b\), the first crossing of \(a\) occurs at \(T\), and \(M_\rho\le b\le\E T\). For \(a>b\), the level is never crossed and the right side of \eqref{eq:moderate} is \(n\). Thus the same process satisfies the definition at every \(a\).
\end{proof}

\paragraph{Relation to fixed-horizon and weak e-detectors.}
Call \(M\) a \emph{fixed-horizon e-detector} if, under every \(P\in\cP\),
\begin{equation}\label{eq:fixed-horizon-edetector}
  \sup_{\rho\le n}\E_{P^\infty}M_\rho\le n
  \qquad\text{for every deterministic integer }n\ge1 .
\end{equation}
Equivalently, \(\E_{P^\infty}M_{\tau\wedge n}\le n\) for every stopping time \(\tau\) and every \(n\). Replacing \(n\) on the right by \(\E_{P^\infty}(\tau\wedge n)\) recovers strong validity, by letting \(n\) increase and applying Fatou's lemma. A \emph{weak e-detector} \citep{universality} satisfies
\begin{equation}\label{eq:weak-edetector}
    \E_{P^\infty}\!\left[M_{T_a}\ind\{T_a<\infty\}\right]\le\E_{P^\infty}T_a
    \qquad(a>0,\ P\in\cP),
\end{equation}
where the payoff is zero on an infinite crossing time.

\begin{proposition}\label{prop:moderate-intersection}
A process is a moderate e-detector if and only if it is both a fixed-horizon e-detector and a weak e-detector.
\end{proposition}
\begin{proof}
Suppose \eqref{eq:moderate} holds. For a stopping time \(\tau\le n\), take \(\rho=\tau\wedge T_a\) and let \(a\) increase to infinity. Each path of \(M\) is bounded through the finite time \(n\), so \(\rho=\tau\) eventually. Fatou's lemma gives \(\E M_\tau\le n\). Next fix \(a\), take \(\rho=T_a\wedge n\), and let \(n\) increase. On \(\{T_a<\infty\}\) the stopped payoff eventually equals \(M_{T_a}\), so Fatou gives \eqref{eq:weak-edetector}.

Conversely, for \(\rho\le n\wedge T_a\), fixed-horizon validity gives \(\E M_\rho\le n\). If \(\E T_a<\infty\), then \(T_a<\infty\) almost surely and \(M_\rho\le M_{T_a}\), because every value strictly before the first crossing is below \(a\). Weak validity then gives \(\E M_\rho\le\E T_a\). Together these yield \eqref{eq:moderate}, including when \(\E T_a=\infty\).
\end{proof}

For fixed-horizon e-detectors alone the corresponding statement at a specified \(b\) is that \eqref{eq:fhi} holds if and only if \(T=T_b(M)\) for some such \(M\). Indeed, the crossing argument above uses only \(\E M_{T_b\wedge n}\le n\) to give \eqref{eq:fhi}, and the process \(b\ind\{T\le t\}\) is fixed-horizon valid as soon as \eqref{eq:fhi} holds. The uniform clock in Section~\ref{sec:fhi} shows why the additional weak condition matters for ARL control at that same scale.

The weak, moderate and strong classes are strictly nested. For the weak-to-moderate distinction, take the ARL-valid alarm \(T\) in Theorem~\ref{thm:paradox} with \(b>4\). Its process \(M_t=b\ind\{T\le t\}\) is weak because \(\E_{P^\infty}T=b\), but \(\E_{P^\infty}M_1\ge b/4>1\), violating \eqref{eq:fixed-horizon-edetector}. Section~\ref{sec:martingales} gives a moderate e-detector that fails strong validity.

\paragraph{The role of the threshold.}
One moderate e-detector gives both guarantees at every positive threshold. The converse in Theorem~\ref{thm:moderate-representation} constructs a process for each specified threshold. To see why this order of quantifiers matters, let \(Y\) take values 1 and 2 with equal probability at the first observation, and set \(H_1=Y\), \(H_t=t-1\) for \(t\ge2\). For \(1<a\le2\), the crossing time is 1 or 3 with equal probability. At \(a\le1\) it is 1, and at \(a>2\) it is \(\lceil a\rceil+1\). All these alarms satisfy the FHI and ARL requirements at their respective scales. Yet any process realizing these same crossings at levels 1 and 2 must have \(M_1\ge1\) almost surely and \(M_1\ge2\) with probability at least one half. This contradicts \(\E M_1\le1\).

\paragraph{Verifying the two conditions in a construction.}
Fixed-horizon validity is preserved by convex combinations in a common filtration, since \eqref{eq:fixed-horizon-edetector} can be averaged over components. To establish moderate validity of the resulting process, one must also control its payoff at its own crossing times as in \eqref{eq:weak-edetector}. A simple way to construct a fixed-horizon e-detector is to accumulate fixed-time e-values. If \(Z_j\ge0\) is \(\cF_j\)-measurable and \(\E_{P^\infty}Z_j\le1\) for every \(P\in\cP\), then \(M_t=\sum_{j=1}^t Z_j\) satisfies \eqref{eq:fixed-horizon-edetector} because \(M_{\tau\wedge n}\le M_n\) and \(\E_{P^\infty}M_n\le n\). Marginal e-validity, however, need not give ARL at the crossing. For a fair bit \(H\) observed at time one, set \(Z_1=2H\), \(Z_2=2(1-H)\), and \(Z_j=1\) thereafter. Each increment has expectation one, and \(M_{T_2}=2\) surely. Yet \(T_2=2-H\) has mean \(3/2\). This failure occurs even with zero overshoot.

There is a useful intermediate case. Suppose that under each pre-change law the increments \(Z_j\) are \emph{associated}: any two coordinatewise nondecreasing functions of finitely many increments have nonnegative covariance whenever it exists \citep{association}. The event \(\{M_{j-1}<a\}\) is decreasing in those increments, so
\[
 \E M_{T_a\wedge n}
 =\sum_{j=1}^n\E[Z_j\ind\{M_{j-1}<a\}]
 \le\sum_{j=1}^n\E Z_j\,P(M_{j-1}<a)
 \le \E(T_a\wedge n).
\]
Since \(M\) is increasing, this proves moderate validity, including any overshoot. If instead the one-step bounds \(\E[Z_j\mid\cF_{j-1}]\le1\) hold, \(M_t-t\) is a supermartingale and the sum is strong. Section~\ref{sec:moderate-constructions} gives a running count for which moderate validity holds and strong validity fails.

\subsection{Asymptotic growth and finite-sample detection delay}\label{sec:growth-delay}

E-processes, strong e-detectors, moderate e-detectors and fixed-horizon e-detectors have the same attainable asymptotic log growth per observation. An e-process is a nonnegative adapted process with null expectation at most one at every stopping time. Setting its time-zero value to zero gives a strong e-detector. Every strong e-detector is moderate, and every moderate e-detector satisfies \eqref{eq:fixed-horizon-edetector}. In the other direction, let \(M\) be a fixed-horizon e-detector and put \(E_0=1\), \(E_t=p_tM_t\) with \(p_t=1/[t(t+1)]\) for \(t\ge1\). For each pre-change law and each bounded stopping time \(\tau\ge1\),
\[
 \E E_\tau
 =\sum_{n\ge1}(p_n-p_{n+1})\E[M_\tau\ind\{\tau\le n\}]
 \le\sum_{n\ge1}(p_n-p_{n+1})n=1,
\]
since \(M_\tau\ind\{\tau\le n\}\le M_{\tau\wedge n}\). By truncation and Fatou's lemma, \(E\) is an e-process. The deterministic cost in log wealth is \(\log[t(t+1)]=o(t)\) under every alternative. For the value of the optimal growth rate against a given iid alternative and a general composite iid null, see \citet{ramramdasgrowth}.

\paragraph{Worst-case delay in the powerless testing experiment.}
Return to the pre-change class and post-change law \(Q\) of Theorem~\ref{thm:paradox}. For each integer \(b\ge3\), the optimal values of Lorden's delay \eqref{eq:delay} are given in the table below.
\begin{center}
\begin{tabular}{@{}lc@{}}
\hline
False-alarm requirement at scale \(b\) & Infimum worst-case delay \\
\hline
ARL at least \(b\) & \(2\) \\
ARL at least \(b\) and \eqref{eq:fhi} (moderate e-detectors) & \((b+1)/2\) \\
Level-\(b\) crossing of a strong e-detector & \(b\) \\
\hline
\end{tabular}
\end{center}

\paragraph{Detection by a deadline after an immediate change.}
Now let the bits be iid fair under \(P\), and let every bit equal one under \(Q\). For an integer \(m\ge2\), divide the stream into disjoint blocks of length \(m\) and let \(T_m\) be the end of the first all-ones block. Under \(P^\infty\), \(T_m/m\) is geometric with success probability \(2^{-m}\), so the ARL is exactly \(b_m=m2^m\). A union bound gives \(P^\infty(T_m\le n)\le\lfloor n/m\rfloor 2^{-m}\le n/b_m\) for every \(n\). By Theorem~\ref{thm:moderate-representation}, \(T_m\) is the level-\(b_m\) crossing of a moderate e-detector. Under an immediate change, \(T_m=m\) surely.

Consider any level-\(b_m\) crossing time \(S\) of a strong e-detector, allowing independent randomization. For any integer \(k\ge1\), let \(\sigma_k\) be the first zero or time \(k\), whichever comes first. Under \(P^\infty\), \(\E\sigma_k=\sum_{j=0}^{k-1}2^{-j}=2(1-2^{-k})\). Conditional on the first \(k\) bits all being ones, the data through \(k\) have exactly their law under \(Q^\infty\), and \(\sigma_k=k\). Strong validity at \(S\wedge\sigma_k\) gives
\[
 2^{-k}Q^\infty(S\le k)
 \le P^\infty(S\le\sigma_k)
 \le \frac{\E_{P^\infty}\sigma_k}{b_m}.
\]
Consequently the two probabilities of detection by the end of the first block satisfy
\[
 Q^\infty(T_m\le m)=1,\qquad
 Q^\infty(S\le m)\le\frac{2(1-2^{-m})}{m}\longrightarrow0.
\]
This also yields a gap in expected delay after an immediate change. Write \(h=\lfloor\log_2 b_m\rfloor\). Summing \(Q^\infty(S>k)\ge 1-(2^{k+1}-2)/b_m\) over \(0\le k<h\) gives \(\E_{Q^\infty}S\ge h-2\). The moderate e-detector takes exactly \(m\) observations, so it saves at least \(\lfloor\log_2 m\rfloor-2\) observations in this comparison.

\subsection{Martingale representations}\label{sec:martingales}

Fix a pre-change law \(P\in\cP\) and write \(\E\) for expectation under \(P^\infty\). For a moderate e-detector, consider the payoff stopped at the crossing of \(a\) and ask how much initial capital a martingale needs to cover it through deadline \(n\). The allowable capital is the smaller of \(n\) and the mean time to that crossing. For fixed-horizon validity the full budget \(n\) is available, while for strong validity one unit becomes available with each observation.

\begin{theorem}\label{thm:martingale-representations}
Let \(M\) be nonnegative and adapted, with \(M_0=0\) and \(\cF_0\) trivial.
\begin{enumerate}
\item[(i)] \emph{Fixed horizon.} For each integer \(n\ge1\), \(\sup_{\rho\le n}\E M_\rho\le n\) if and only if there exists a nonnegative martingale \(K^{P,n}\) such that
\[
    K^{P,n}_0=n,\qquad M_t\le K^{P,n}_t\quad(0\le t\le n).
\]
Equivalently, \(M_t/n\) is dominated through \(n\) by a test martingale starting at one. The least initial value of a dominating martingale through \(n\) is \(\sup_{\rho\le n}\E M_\rho\) whenever this supremum is finite.
\item[(ii)] \emph{Moderate e-detector.} Condition~\eqref{eq:moderate} holds under \(P^\infty\) if and only if for every \(a>0\) and \(n\ge1\) there exists a nonnegative martingale \(K^{P,a,n}\) such that
\[
    K^{P,a,n}_0=\min\{n,\E T_a\},\qquad
    M_{t\wedge T_a}\le K^{P,a,n}_t\quad(0\le t\le n).
\]
\item[(iii)] \emph{Strong e-detector} \citep[Theorem~8.10]{universality}. The inequality \(\E M_\rho\le\E\rho\) holds for every stopping time \(\rho\) if and only if there exists one integrable martingale \(N^P\) such that
\[
    N^P_0=0,\qquad M_t\le t+N^P_t\quad(t\ge0).
\]
Here \(N^P\) may take either sign. All dominations hold \(P^\infty\)-almost surely. For a composite pre-change class the statements apply separately to every \(P\in\cP\).
\end{enumerate}
\end{theorem}
\begin{proof}
In each direction that uses the Snell envelope, the assumed expectation bound at deterministic times makes each \(M_t\) integrable. For (i), bounded optional stopping gives \(\E M_\rho\le K^{P,n}_0\) for any dominating martingale and any \(\rho\le n\). To attain the least initial value, use the finite-horizon Snell envelope \citep[Sec.~33.2]{daviskaratzas}. Starting at \(S_n=M_n\), work backwards by
\[
    S_t=\max\{M_t,\E[S_{t+1}\mid\cF_t]\}.
\]
The process \(S\) is a supermartingale. Until the first time \(S_t=M_t\), the recursion uses the conditional expectation, so \(S\) stopped at that time is a martingale. Thus \(S_0=\sup_{\rho\le n}\E M_\rho\). Write its Doob decomposition as \(S=K-A\), with \(A_0=0\) and \(A\) predictable and nondecreasing. Then \(K\ge S\ge M\) and \(K_0=S_0\). Adding the constant \(n-S_0\) gives the stated initial value when \(S_0\le n\).

For (ii), use the same Snell envelope with reward \(M_{t\wedge T_a}\) through \(n\). As \(\sigma\) ranges over stopping times bounded by \(n\), the times \(\sigma\wedge T_a\) range over all stopping times bounded by \(n\wedge T_a\). Thus the least initial capital is exactly the left side of \eqref{eq:moderate}. Adding a constant gives the stated initial value.

For (iii), apply the same recursion through each finite deadline \(h\) to the payoff \(Y_t=M_t-t\). Under strong validity, the resulting envelope \(U^{(h)}\) starts at zero, since every bounded stop has \(\E Y_\rho\le0\) and stopping at zero attains equality. For fixed \(t\), enlarging \(h\ge t\) enlarges the set of possible stops, so \(U_t^{(h)}\) increases with \(h\). Since \(U_t^{(h)}\ge Y_t\ge-t\) and \(\E U_t^{(h)}\le U_0^{(h)}=0\), monotone convergence gives an integrable limit \(U_t\). Conditional monotone convergence in the supermartingale inequality gives \(\E[U_{t+1}\mid\cF_t]\le U_t\). The martingale in the Doob decomposition of \(U\) therefore starts at zero and dominates \(Y\). Conversely, the stated domination gives \(\E M_{\rho\wedge h}\le\E(\rho\wedge h)\) by bounded optional stopping. For \(\E\rho<\infty\), Fatou's lemma and monotone convergence give \(\E M_\rho\le\E\rho\). An infinite mean imposes no further bound.
\end{proof}

A fixed-horizon e-detector is strong precisely when the martingales in (i) can be chosen so that, at each time \(t\), \(K^{P,n}_t-n\) is the same for every deadline \(n\ge t\). Indeed, (iii) gives \(K^{P,n}_t=n+N^P_t\ge M_t+(n-t)\) through time \(n\). Conversely, such a choice defines one martingale \(N^P_t=K^{P,n}_t-n\) on all finite times. Taking \(n=t\) for \(t\ge1\) gives (iii).

\paragraph{Explicit martingales for increasing processes.}
If \(M\) is increasing, the largest expected stopped payoff through \(n\wedge T_a\) is attained at \(n\wedge T_a\) itself. Thus a least-cost martingale in (ii) is simply
\[
 K^{P,a,n}_t=\E_{P^\infty}[M_{n\wedge T_a}\mid\cF_t],\qquad 0\le t\le n .
\]
Its terminal payoff dominates \(M_{t\wedge T_a}\) pathwise, and every dominating martingale must cover that payoff at time \(n\). As soon as its mean is within both budgets, adding the deterministic difference \(\min\{n,\E T_a\}-\E M_{n\wedge T_a}\) gives the prescribed initial capital. This applies in particular to the sums of associated e-values above.

For the process \(M_t=b\ind\{T\le t\}\) of Theorem~\ref{thm:moderate-representation}, a least-cost martingale through \(n\) has the explicit form
\[
        K_t=bP^\infty(T\le n\mid\cF_t),\qquad 0\le t\le n.
\]
It equals \(b\) once the alarm sounds, and its terminal value is \(M_n\), so every dominating martingale must start with at least \(\E M_n=K_0\). Condition~\eqref{eq:fhi} bounds this initial value by \(n\). With \(\E T\ge b\), it is also at most \(\E T\), giving the two budgets in~\eqref{eq:moderate} at the alarm threshold.

\paragraph{Why the deadline matters.}
For an iid sequence of fair coins, let \(T=2\) if the first toss is heads and \(T=6\) otherwise. Then \(\E T=4\) and \(P(T\le n)\le n/4\) at every deadline. Hence \(M_t=4\ind\{T\le t\}\) is a moderate e-detector by the construction in Theorem~\ref{thm:moderate-representation}. Consider the stopping time \(\rho=2\) on heads and \(\rho=1\) on tails. Then \(\E M_\rho=2>3/2=\E\rho\), which excludes a strong martingale representation as in (iii). Nor can a single test martingale \(L\) starting at one dominate \(M_t/t\) at every \(t\ge1\). Stopping at \(T\) would give
\[
       1=\E L_T\ge\E[M_T/T]=\tfrac12(4/2+4/6)=\tfrac43 .
\]
Thus the strong e-detectors form a strict subclass of the moderate e-detectors, even with iid observations.

\section{Constructing moderate (or strong) e-detectors}\label{sec:charts}

Strong validity always refers to a specified filtration. We first give constructions that are strong in the filtration in which their conditional expectations or e-process inequalities hold. We then give examples that are moderate in the full observation filtration and exhibit stopping times at which strong validity fails.

\subsection{Strong e-detectors from likelihood ratios and e-processes}\label{sec:strong-constructions}
\paragraph{Shiryaev--Roberts and CUSUM.}
Under a specified iid pre-change law \(P\), let \(L_t=(dQ/dP)(X_t)\) be a one-observation likelihood ratio for a specified \(Q\ll P\). More generally, for a composite null, take any nonnegative adapted factors with \(\E_P[L_t\mid\cF_{t-1}]\le1\) under every null. Starting both statistics at zero, form
\begin{equation}\label{eq:charts}
 R_t=(1+R_{t-1})L_t,\qquad C_t=\max\{1,C_{t-1}\}L_t .
\end{equation}
These are the multiplicative Shiryaev--Roberts (SR) and Page CUSUM recursions \citep{page,roberts}. Both processes are strong e-detectors in the observation filtration. Indeed, \(C_t\le R_t\) pathwise and \(R_t-t\) is a supermartingale, so \(\E_P C_\rho\le\E_P R_\rho\le\E_P\rho\) at bounded stopping times and hence, by truncation, at integrable ones. In particular, either stopping time \(T=\inf\{t\ge1:R_t\ge b\}\) or \(T=\inf\{t\ge1:C_t\ge b\}\) satisfies
\begin{equation}\label{eq:truncated}
 bP(T\le n)\ \le\ \E[R_{T\wedge n}]\ \le\ \E[T\wedge n]\ \le\ n .
\end{equation}
The second inequality is bounded optional stopping. This gives \eqref{eq:fhi} at once. If \(\E T<\infty\) then \(T<\infty\) almost surely, so taking \(n\to\infty\) in \eqref{eq:truncated} gives \(\E T\ge b\). If \(\E T=\infty\) the ARL requirement already holds. This argument applies at the raw LR threshold \(b\) (log threshold \(\log b\)). For exact likelihood ratios, \(R_t-t\) is itself a martingale. In Theorem~\ref{thm:martingale-representations} one can therefore take \(N_t^P=R_t-t\) and \(K_t^{P,n}=R_t+(n-t)\) for either chart.

\paragraph{General e-SR and e-CUSUM.}
The same proof can use evidence processes that have no one-step product representation. For each start \(j\ge1\), let \(E^{(j)}\) be a nonnegative adapted process equal to one before \(j\), with \(\E_P E^{(j)}_\rho\le1\) under every null at every bounded stopping time \(\rho\) in the observation filtration. Such restarted e-processes yield the e-detectors of \citet{shin},
\[
          R_t=\sum_{j=1}^t E_t^{(j)},\qquad
          C_t=\max_{1\le j\le t}E_t^{(j)}.
\]
Indeed, \(E^{(j)}_\rho=1\) on \(\{\rho<j\}\), giving
\[
 \E_P R_\rho
 =\sum_{j\ge1}\E_P[E^{(j)}_\rho\ind\{\rho\ge j\}]
 \le \sum_{j\ge1}P(\rho\ge j)=\E_P\rho .
\]
The same inequality holds for \(C\le R\). Taking \(\rho=T\wedge n\) gives \eqref{eq:truncated} and both requested guarantees. Choosing \(E_t^{(j)}=\prod_{i=j}^t L_i\) recovers exactly the ordinary SR and CUSUM recursions in \eqref{eq:charts}. For example, a nonparametric detector for a rise in the conditional mean of \(X_t\in[0,1]\) above \(\mu_0\in(0,1)\) can use \(L_t=1+\lambda_t(X_t-\mu_0)\) with any predictable \(\lambda_t\in[0,1/\mu_0]\). Its validity extends to every null with \(\E[X_t\mid\cF_{t-1}]\le\mu_0\).

Thus both restarted processes are strong, even when the component e-processes lack a product representation. Their crossing times satisfy \eqref{eq:ohi} by Section~\ref{sec:ohi}.

\paragraph{What can serve as evidence after a candidate changepoint?}
The restart construction transfers a testing method for a given pre-change model directly to change detection. The examples of \citet[Sec.~2.6]{shin} include the onset of a difference between two streams, the onset of dependence between two coordinates, a loss of symmetry or log-concavity, and mean changes with bounded, sub-Gaussian, or heavy-tailed observations subject to moment constraints. Robust mean processes can also accommodate Huber contamination when its fraction is bounded in advance. In each case the evidence depends on the statistical problem. The argument giving the two false-alarm guarantees is the same.

For example, suppose successive pairs \((X_t,Y_t)\) are iid, with equal but otherwise unknown marginal laws before the change. Given any function \(f_t\) chosen using past pairs and taking values in \([-1,1]\), use
\[
                 L_t=1+\lambda_t\{f_t(X_t)-f_t(Y_t)\},\qquad 0\le\lambda_t\le\tfrac12,
\]
where the stake \(\lambda_t\) is predictable. The two terms in braces have the same conditional expectation under the pre-change law. One may therefore use a bounded kernel score or a classifier fitted to past pairs and substitute \(L_t\) in \eqref{eq:charts}. If a fixed score \(f\) has \(\E[f(X)-f(Y)]>0\) after the change, it gives positive expected log growth at all sufficiently small constant stakes, since the derivative of \(\E\log L_t\) at \(\lambda=0\) is precisely this mean difference.

For an exchangeable pre-change sequence, one can use its randomized conformal ranks. In their own filtration the corresponding conformal \(p\)-values \(U_t\) are independent uniforms \citep[Sec.~2.6]{shin}. A predictable betting density \(f_t\) on \([0,1]\) gives the factor \(f_t(U_t)\). The resulting SR and CUSUM processes are strong in the filtration of the ranks. This gives \eqref{eq:ohi} for horizons chosen from those ranks. Strong validity for horizons using the raw observations would require a separate argument in that larger filtration.

Even a pre-change density known only up to a normalizing constant can furnish a factor. Suppose the iid observations have density proportional to a positive integrable function \(h\) on \(\mathbb R^d\). Choose from the past a \(C^1\) diffeomorphism \(g_t\) of \(\mathbb R^d\) and put
\[
             L_t=\frac{h(g_t(X_t))\,|\det Dg_t(X_t)|}{h(X_t)} .
\]
A change of variables gives \(\E_P[L_t\mid\cF_{t-1}]=1\), since the numerator and denominator integrate to the same constant with respect to Lebesgue measure. Equation~\eqref{eq:charts} therefore gives strong e-detectors in the observation filtration without computing that constant. In each of these constructions the procedure designer chooses how to measure departures from the pre-change law. The process bound then controls every deterministic deadline through the same crossing argument.

\subsection{Moderate e-detectors in the full observation filtration}\label{sec:moderate-constructions}

\paragraph{Counting exceedances of a reference median.}
After an initial reference sample has been collected, an upward shift can be monitored by counting observations above one of its order statistics, as in precedence charts \citep{precedence}. Consider the following running count. Under the pre-change law let \(X_1,X_2,\ldots\) be iid from any continuous distribution with CDF \(F\). Use the first three observations as the reference sample and write \(R\) for their median. For \(t\ge4\) let \(H_t=\ind\{X_t>R\}\). Set \(M_t=0\) for \(t\le3\), and thereafter report
\[
                    M_t=2\sum_{s=4}^{t}H_s .
\]
The three reference observations count toward the run length. Conditional on \(R\), the indicators are iid Bernoulli with parameter \(p=1-F(R)\). The median of three iid uniforms has the \(\mathrm{Beta}(2,2)\) distribution, so \(p\) has that same distribution. In particular, \(\E p=1/2\), \(\E p^2=3/10\), and \(\E(1/p)=3\).

The process is moderate in the full filtration. It is increasing and \(\E M_n=(n-3)^+\le n\), giving \eqref{eq:fixed-horizon-edetector}. At any threshold \(a>0\), write \(j=\lceil a/2\rceil\). The crossing payoff is \(2j\), and, conditional on \(R\), it takes a mean of \(j/p\) monitoring observations to see \(j\) exceedances. Thus \(\E T_a=3+3j\ge 2j\), proving \eqref{eq:weak-edetector} for every continuous pre-change law.

To see why strong validity fails, inspect through observation four, then continue for \(\ell\) more observations only if \(H_4=1\). The stopping time \(\rho=4+\ell H_4\) uses only the reported count. An initial exceedance makes a low reference median more likely, so it also increases the chance of later exceedances. Indeed, for any \(s>4\), \(\E[H_4H_s]=\E p^2=3/10\). Consequently
\[
  \E M_\rho=1+\tfrac35\ell,\qquad
  \E\rho=4+\tfrac12\ell .
\]
Strong validity fails for every integer \(\ell>30\), even in the filtration of the count itself. With a known population median in place of \(R\), each conditional expected increment after time three equals one and the same count is strong.

\paragraph{A Shewhart chart with time-varying control limits.}
A detector can also have exact ARL and fail \eqref{eq:ohi} using only its alarm history. Suppose a \(p\)-value \(U_t\) is computed from each incoming observation and is uniform conditional on the full pre-change past. Signal at the first \(U_t\le h_t\). To spend exactly \(1/b\) of false-alarm probability at each of the first two looks and then maintain a constant control limit, take \(b>2\) and
\[
     h_1=\frac1b,\qquad h_2=\frac1{b-1},\qquad
     h_t=h=\frac{b-2}{(b-1)^2}\quad(t\ge3).
\]
The unconditional probabilities \(P(T=1)\) and \(P(T=2)\) are both \(1/b\). Each later first-alarm probability is at most \(h<1/b\), proving \eqref{eq:fhi}. The mean is \(\E T=2-1/b+(1-2/b)/h=b\). Theorem~\ref{thm:moderate-representation} therefore gives the moderate e-detector \(M_t=b\ind\{T\le t\}\). At the horizon \(\sigma=T\wedge2\), however,
\[
 bP(T\le\sigma)=2>2-1/b=\E\sigma .
\]
Thus this alarm cannot be the level-\(b\) crossing of any strong e-detector. With the constant control limit \(h_t=1/b\) throughout,  strong validity of the same indicator construction can be established via a simple geometric-clock calculation.

\paragraph{A moderate e-detector from blockwise evidence.}
Suppose a statistic \(L_k\ge0\) becomes available only at the end \(t_k\) of a deterministic block, with \(0=t_0<t_1<\cdots\), \(d_k=t_k-t_{k-1}\), and \(\E_P[L_k\mid\cF_{t_{k-1}}]\le1\). Use block SR with budget equal to the number of new observations,
\[
       S_0=0,\qquad S_k=(S_{k-1}+d_k)L_k .
\]
Report \(M_{t_k}=S_k\) at a block end and \(M_t=0\) between block ends. We verify both conditions of Proposition~\ref{prop:moderate-intersection} in the filtration that reveals each observation as it arrives. For fixed-horizon validity, \(S_k-t_k\) is a supermartingale in the block-end filtration. Given a deadline \(n\), let \(k=\max\{i:t_i\le n\}\). For any stopping time \(\rho\le n\), let \(J\) be the index of the first block ending at or after \(\rho\), clipped at \(k\). Then \(J\) is a bounded stopping time in the block-end filtration and \(M_\rho\le S_J\) because the process reports zero except at block ends. Thus \(\E_P M_\rho\le\E_P S_J\le\E_P t_J\le n\).

For weak validity, fix any threshold \(a>0\), let \(K_a=\inf\{k:S_k\ge a\}\), and write \(T_a=t_{K_a}\), with \(t_\infty=\infty\). Bounded optional stopping gives \(\E_P S_{K_a\wedge k}\le\E_P t_{K_a\wedge k}\). On finite crossings the left-hand payoff eventually equals \(M_{T_a}\), including any overshoot. Fatou's lemma on the left and monotone convergence on the right give
\[
    \E_P[M_{T_a}\ind\{T_a<\infty\}]\le\E_P T_a .
\]
Thus the block process is a moderate e-detector at every threshold. For the fair-bit example of Section~\ref{sec:growth-delay}, take blocks of length \(m\) and \(L_k=2^m\ind\{\text{all bits in block }k\text{ are ones}\}\). Before the first all-ones block, \(S_k=0\) at each block end. At the end of that first block, \(S_k=m2^m=b_m\). Thus block SR realizes the stated alarm time and its exact ARL.

\paragraph{Why seeing part of a block matters.}
Take \(m=2\). After one fair bit the reported value is \(M_1=0\), and at the end of the pair it is \(M_2=8X_1X_2\). At the fixed block end, \(\E M_2=2\), the budget for two observations. Now use the stopping time \(\rho=1+X_1\). Upon seeing a zero, stop immediately because the second bit cannot change the zero payoff. Upon seeing a one, inspect the second bit. This preserves the entire expected payoff while reducing the expected time spent.
\[
       \E M_\rho=8P(X_1=X_2=1)=2,\qquad \E\rho=3/2 .
\]
Thus the block-SR process fails strong validity in the full observation filtration. Its level-eight alarm also violates \eqref{eq:ohi}, since \(8P(T_8\le\rho)=2\). If information arrives only at complete block ends, optional stopping for \(S_k-t_k\) gives \(\E S_J\le\E t_J\) for any bounded block stopping index \(J\). In that filtration block SR is strong with elapsed observations \(t_J\) as the clock. When blocks have length one, this is the usual strong e-detector in the full observation filtration.

\section{What should accompany an ARL guarantee?}\label{sec:practice}

A paper claiming ARL control should specify the pre-change class \(\cP\), the nominal scale \(b\), and how likely the detector is to signal over the period a user might monitor. Write \(G_P(n)=P^\infty(T\le n)\). At the same \(b\) for which \(\inf_{P\in\cP}\E_{P^\infty}T\ge b\), we advocate the fixed-horizon guarantee
\[
        \sup_{P\in\cP}G_P(n)\le n/b\qquad\text{for every integer }1\le n<b.
\]
Larger deadlines satisfy the inequality automatically. The supremum matters even when the detector has exactly the same ARL under every pre-change law. For example, take the detector in Figure~\ref{fig:runlength} at \(b=1{,}000\). At the very same deadline of \(750\) observations, \eqref{eq:mixture} gives \(G_{P_1}(750)\simeq0.657\) and \(G_{P_4}(750)\simeq0.940\). The first law satisfies the bound of \(0.750\) at this deadline. The second violates it.

\paragraph{What simulations can establish.}
In a nonparametric problem, \(\cP\) often contains uncountably many distributions. Simulating from \(P_1,\ldots,P_K\) estimates \(G_{P_1}(n),\ldots,G_{P_K}(n)\). Even with infinitely many runs, their maximum is only a lower bound on \(\sup_{P\in\cP}G_P(n)\). Increasing the number of runs under \(P_1\) in the preceding example would estimate \(0.657\) ever more precisely while missing the violation under \(P_4\). A simulation can uncover a failure at a particular law and deadline. Extending favorable results to the entire class requires a mathematical argument. If the run-length law is provably distribution-free over \(\cP\), simulation under any one member estimates the common curve. A proof that a specified law maximizes \(G_P(n)\) at the deadlines of interest likewise reduces the simulation to that law.

For an empirical assessment, report the laws used, plot the estimated \(G_P(n)\) against \(n/b\) starting at the first observation, and quantify Monte Carlo uncertainty. With \(R\) independent runs, the number of alarms by \(n\) is binomial with parameters \(R\) and \(G_P(n)\). Simultaneous confidence bounds over the reported laws and horizons distinguish an apparent crossing of \(n/b\) from sampling variation. If simulations also determine the chart's threshold, evaluate the selected threshold on independent runs. Such evaluations can show how conservative a proved guarantee is for distributions that matter in an application. Examples of simulation-based calibration include \citet{hawkins} and \citet{cobb}.

\paragraph{A uniform guarantee by construction.}
It is often simpler to prove the two inequalities from the assumptions defining \(\cP\) than to locate a least-favorable law. For example, the bounded-mean chart in Section~\ref{sec:strong-constructions} uses only \(0\le X_t\le1\) and \(\E[X_t\mid\cF_{t-1}]\le\mu_0\) to verify its one-step betting inequality. That calculation gives both false-alarm guarantees for every pre-change law satisfying those assumptions, however the actual run-length curves vary. More generally, Proposition~\ref{prop:moderate-intersection} gives two conditions on the monitoring statistic. One bounds its expected value up to each fixed deadline. The other bounds its expected payoff at its own threshold crossings. Establishing these under the stated pre-change assumptions makes the statistic a moderate e-detector. Theorem~\ref{thm:moderate-representation} then gives ARL and fixed-horizon control at every threshold. Strong e-detectors also cover data-dependent monitoring horizons through \eqref{eq:ohi}.

\paragraph{Conclusion.}
In our example, every level-\(\alpha\) sequential test has power at most \(\alpha\), even if the change is known to occur before the first observation. Yet under ARL control alone the optimal worst-case detection delay is two, however large the required ARL. Requiring \eqref{eq:fhi} at the same scale raises the infimum delay to \((b+1)/2\) for integer \(b\ge3\). In our view, this is the final nail in the coffin for ARL as the sole measure of false-alarm control. Every sequential changepoint paper that invokes the ARL should also address the probability of an early alarm. We recommend \eqref{eq:fhi} as a common standard and, whenever protection is claimed for a whole pre-change class, a justification that covers that class.

\paragraph{Acknowledgements.}
The first draft was developed iteratively by GPT and the author, under the author's direction, after which the author polished some of the writing and organization.

\appendix

\section{Local false-alarm control and local e-detectors}\label{app:local}
\setcounter{equation}{0}
\renewcommand{\theequation}{\thesection.\arabic{equation}}

There are several ways to rule out the paradox of Section~\ref{sec:example}. We have advocated \eqref{eq:fhi} because it answers a simple question about the first \(n\) observations. A user who takes over a monitor that has already run for \(s\) observations without an alarm may care more about the chance of an alarm in the \emph{next} \(m\) observations. This is the motivation for the local false-alarm criterion proposed by \citet{tart2005} and discussed by \citet[pp.~400, 404]{tart2008} in his response to \citet{mei}. We develop its e-detector equivalent here.

\subsection{A prescribed window and the local-horizon inequality}\label{sec:local-window}

For a prescribed window length \(m\) and tolerance \(\alpha\in(0,1)\), Tartakovsky's criterion requires
\begin{equation}\label{eq:prescribed-window}
  P^\infty(T\le s+m\mid T>s)\le\alpha
   \qquad\text{for every }s\ge0\text{ and }P\in\cP .
\end{equation}
Throughout this appendix conditional probabilities and expectations given events are required only when those events have positive probability. The conditioning in \eqref{eq:prescribed-window} averages over all histories that have survived to \(s\).

Controlling a single prescribed window already forces the delay in our paradoxical example to diverge as the tolerance tends to zero, thus avoiding the paradox. Indeed, taking \(s=0,m,2m,\ldots\) successively gives
\(P^\infty(T>jm)\ge(1-\alpha)^j\). In the experiment of Theorem~\ref{thm:paradox}, \eqref{eq:transfer} applied to \(\{T\le jm\}\) gives the same survival bound under \(Q^\infty\). Since \(Q^\infty(T>n)\ge Q^\infty(T>jm)\) for \((j-1)m<n\le jm\),
\begin{equation}\label{eq:single-window-delay}
 \cD_Q(T)\ge\E_{Q^\infty}T
 \ge 1+m\sum_{j=1}^\infty(1-\alpha)^j
 =1+\frac{m(1-\alpha)}{\alpha}.
\end{equation}
In particular, taking \(\alpha=m/b\) for fixed \(m<b\) gives the lower bound \(b-m+1\).

This protection can hold even when \eqref{eq:fhi} fails. For \(1<m<b\), check for an alarm only at times \(1,1+m,1+2m,\ldots\), using a fresh coin with success probability \(q=m/(b+m-1)\) at each check. Every window of \(m\) consecutive observations contains exactly one check, so its conditional alarm probability is \(q\le m/b\). The ARL is \(1+m(1-q)/q=b\), yet \(P^\infty(T=1)=q>1/b\).

We now impose the criterion simultaneously at all window lengths on a common scale \(b\ge1\). We call this the \emph{local-horizon inequality}
\begin{equation}\tag{LHI}\label{eq:lhi}
 P^\infty(T\le s+m\mid T>s)\le \frac mb
 \qquad(s\ge0,\ m\ge1,\ P\in\cP).
\end{equation}
Taking \(s=0\) recovers \eqref{eq:fhi}. Taking \(m=1\) gives a bound on the hazard, which in turn implies all the other window bounds.

\begin{proposition}\label{prop:lhi-hazard}
For each \(b\ge1\), \eqref{eq:lhi} is equivalent to each of the following conditions under every pre-change law.
\begin{enumerate}
\item[(i)] \(bP^\infty(T=t)\le P^\infty(T\ge t)\) for every \(t\ge1\).
\item[(ii)] \(P^\infty(T\le s+m\mid T>s)\le1-(1-1/b)^m\) for every \(s\ge0\) and \(m\ge1\).
\item[(iii)] \(b\ind\{T\le t\}-(t\wedge T)\) is a supermartingale in the filtration
\(\mathcal G_t=\sigma(\ind\{T\le j\}:1\le j\le t)\) generated by the alarm history.
\end{enumerate}
\end{proposition}
\begin{proof}
The one-observation case of \eqref{eq:lhi} is (i). Iterating \(P^\infty(T>t)\ge(1-1/b)P^\infty(T>t-1)\) gives (ii), and \(1-(1-1/b)^m\le m/b\). The increment in (iii) is \(b\ind\{T=t\}-\ind\{T\ge t\}\). It vanishes after the alarm. All surviving paths form one atom of \(\mathcal G_{t-1}\), on which the conditional mean increment is \(bP^\infty(T=t\mid T\ge t)-1\). This proves the equivalence with (i).
\end{proof}

Thus \eqref{eq:lhi} implies stochastic domination of a geometric run length of mean \(b\), and hence ARL at least \(b\). Equality of the means forces equality of all the survival probabilities. In Theorem~\ref{thm:paradox}, the \emph{minimum} worst-case delay under \eqref{eq:lhi} is exactly \(b\). Equation~\eqref{eq:single-window-delay} with \(m=1\) gives the lower bound for \(b>1\), and an independent geometric clock attains it for every \(b\ge1\).

\subsection{Local e-detectors}\label{sec:local-e}

The at-risk e-values of \citet[Remark~C.3]{universality} condition on survival to the current observation. We apply this idea to a single process at every threshold. For a nonnegative adapted process \(M\) with \(M_0=0\), write \(M_t^*=\max_{0\le j\le t}M_j\) and recall that \(T_a=\inf\{t\ge1:M_t\ge a\}\).

\begin{definition}[Local e-detector]\label{def:local-e}
We call \(M\) a \emph{local e-detector} for \(\cP\) if
\begin{equation}\label{eq:local-e}
 \E_{P^\infty}[M_t\mid M_{t-1}^*<a]\le1
 \qquad(t\ge1,\ a>0,\ P\in\cP).
\end{equation}
\end{definition}
In words, the value reported at time \(t\) must be an e-value among the runs that have survived through \(t-1\) at any specified threshold \(a\).

\begin{theorem}[Representation of local false-alarm control]\label{thm:lhi}
Fix \(b\ge1\). An alarm \(T\) satisfies \eqref{eq:lhi} at scale \(b\) if and only if \(T=T_b(M)\) for some local e-detector \(M\). Every local e-detector is moderate.
\end{theorem}
\begin{proof}
Fix \(P\in\cP\) and suppress the subscript \(P^\infty\). Conditional Markov's inequality gives
\[
 P(T_b=t\mid T_b\ge t)
 =P(M_t\ge b\mid M_{t-1}^*<b)
 \le b^{-1}\E[M_t\mid M_{t-1}^*<b]\le b^{-1}.
\]
Proposition~\ref{prop:lhi-hazard} gives \eqref{eq:lhi}. Conversely, given such a \(T\), set
\[
                     M_t=b\ind\{T=t\}.
\]
The process pays once, at the alarm. For \(a\le b\) the conditioning event in \eqref{eq:local-e} is \(\{T\ge t\}\), so Proposition~\ref{prop:lhi-hazard}(i) gives the desired inequality. For \(a>b\) the event is certain and \(bP(T=t)\le1\). The first crossing of \(b\) is exactly \(T\).

Finally, for any local e-detector and any stopping time \(\rho\le n\wedge T_a\), nonnegativity and \eqref{eq:local-e} give
\[
 \E M_\rho\le\sum_{t=1}^n\E[M_t\ind\{T_a\ge t\}]
 \le\sum_{t=1}^nP(T_a\ge t)
 =\E(n\wedge T_a)\le\min\{n,\E T_a\}.
\]
This is precisely Definition~\ref{def:moderate}.
\end{proof}

\paragraph{Local and optional horizons.}
Although \eqref{eq:lhi} and \eqref{eq:ohi} give the same optimal delay in our example, neither implies the other. Under iid fair bits, take the strong SR e-detector in \eqref{eq:charts} with \(L_t=2X_t\). At \(b=6\) it alarms at the first pair of consecutive ones, giving \(P(T=2\mid T>1)=1/4>1/6\).

Conversely, use a uniform first observation to draw a geometric alarm time \(T\) of mean \(b>1\), revealing \(T\) immediately. Its hazard given survival is \(1/b\), so \(b\ind\{T=t\}\) is a local e-detector. An observer who knows \(T\) can monitor for a second observation exactly when the alarm is due then. For \(\sigma=1+\ind\{T=2\}\),
\[
       bP(T\le\sigma)-\E\sigma=(1-1/b)^2>0.
\]
This explains the role of the filtration in Proposition~\ref{prop:lhi-hazard}(iii). The full observation history can tell the observer more than survival alone.

\subsection{A p-value characterization at all thresholds}\label{sec:local-p}

Theorem~\ref{thm:lhi} constructs a representing process for each specified \(b\). For a given statistic \(M\), there is also a simple test of whether \emph{all} its crossing times satisfy \eqref{eq:lhi}. Set \(p_t=\min\{1,1/M_t\}\), with \(1/0=\infty\).

\begin{theorem}\label{thm:local-p}
For any nonnegative adapted \(M\) starting at zero, the following are equivalent under every pre-change law.
\begin{enumerate}
\item[(i)] \(T_b(M)\) satisfies \eqref{eq:lhi} for every \(b\ge1\).
\item[(ii)] For every \(t\ge1\) and \(0<u<1\),
\begin{equation}\label{eq:local-p}
 P^\infty(p_t\le u\mid p_1>u,\ldots,p_{t-1}>u)\le u .
\end{equation}
\item[(iii)] For every \(t\ge1\), \(M_t^*\preceq_{\rm st}\max\{M_{t-1}^*,1/U\}\), where \(U\) is an independent uniform random variable on \((0,1)\) and \(\preceq_{\rm st}\) denotes stochastic order.
\end{enumerate}
\end{theorem}
\begin{proof}
With \(u=1/b\), (ii) is the one-step hazard bound for \(T_b\). The case \(b=1\) is automatic. Equivalently, for every \(b>1\),
\[
 P^\infty(M_t^*<b)\ge(1-1/b)P^\infty(M_{t-1}^*<b)
 =P^\infty\bigl(\max\{M_{t-1}^*,1/U\}<b\bigr).
\]
For \(b\le1\) the rightmost probability is zero. This proves (iii) and its converse.
\end{proof}

The same cutoff \(u\) appears in the conditioning event and in the test at time \(t\). The scores \(p_t\) need only be valid at that cutoff among surviving runs. For example, the running minima of iid uniforms satisfy \eqref{eq:local-p} with equality, although their marginal probabilities of falling below \(u\) are \(1-(1-u)^t\).

A useful sufficient condition is that the \(p_t\) be marginally valid and associated \citep{association}. Indeed, \(\{p_t\le u\}\) is decreasing in the \(p\)-values, while survival is increasing. Conditioning on survival can therefore only reduce the probability of a small \(p_t\).

Both applications below use the fact that coordinatewise increasing functions of independent inputs are associated. To see this for one input \(X\), let \(X'\) be an independent copy. For bounded increasing \(f,g\),
\[
  2\operatorname{Cov}(f(X),g(X))
  =\E[(f(X)-f(X'))(g(X)-g(X'))]\ge0 .
\]
For several inputs, condition on the last one. The conditional covariance is nonnegative by induction, and the two conditional means are increasing in the last input by independence. The covariance decomposition proves the claim. The same reasoning applies when both functions are decreasing.

The mean condition \eqref{eq:local-e} is stronger than \eqref{eq:local-p} for a given process. For example, if \(U_t\) are iid uniforms, \(M_t=\min\{2,1/U_t\}\) satisfies (iii), yet \(\E M_1=1+\log 2\). Even a different local e-detector could not reproduce all these crossings simultaneously, since the events \(\{T_b=1\}\) for \(1<b\le2\) already force a time-one mean of at least \(1+\log 2\).

\paragraph{Classical CUSUM.}
For independent nonnegative \(L_i\) with \(\E L_i\le1\), the CUSUM statistic in \eqref{eq:charts} is \(C_t=\max_{1\le j\le t}\prod_{i=j}^t L_i\). At a fixed \(t\), multiplying the factors in reverse order gives a nonnegative supermartingale starting at one. Stopping at its first crossing of \(b\) or after all \(t\) factors yields \(P(C_t\ge b)\le1/b\). Moreover, each \(C_j\) is increasing in the independent factors. Thus the \(p\)-values \(\min\{1,1/C_j\}\) are associated, and \eqref{eq:local-p} proves \eqref{eq:lhi} for classical iid CUSUM. This argument uses independence of the factors.

\newpage
\subsection{Conformal p-values from a shared calibration sample}\label{sec:shared-conformal}

Suppose a reference sample of \(r\) pre-change observations is available before monitoring begins. The same observations can be used to calibrate every subsequent test. What is the chance that the next test rejects, given that none of its predecessors did?

Apply a fixed scoring rule to obtain calibration scores \(C_1,\ldots,C_r\) and a score \(S_t\) for each incoming observation. A rule learned on independent training data can be treated as fixed by conditioning on those data throughout. Assume all the scores are iid with continuous CDF \(F\) under the pre-change law. Here the monitoring clock starts after calibration, so \(\cF_0\) includes the calibration scores. At each look form the split-conformal \(p\)-value
\[
              p_t=\frac{1+\sum_{i=1}^r\ind\{C_i\ge S_t\}}{r+1}.
\]
The rank \((r+1)p_t\) is uniform on \(\{1,\ldots,r+1\}\) by symmetry, so \(P(p_t\le u)\le u\). Reuse of the calibration sample makes the \(p\)-values dependent \citep{batesconformal,gazin}. Each \(p_t\) is increasing in the independent inputs \(C_1,\ldots,C_r,-S_1,-S_2,\ldots\), so they are associated. Hence \(T_b=\inf\{t:p_t\le1/b\}\) satisfies \eqref{eq:lhi} at every \(b\).

\paragraph{The exact hazard.}
Take \(q=k/(r+1)\) with \(1\le k\le r\) and set \(T=\inf\{t:p_t\le q\}\). A hit occurs when \(S_t>C_{(r-k+1)}\), where the calibration scores are ordered increasingly. Given the calibration sample, the hits are iid Bernoulli with parameter \(\theta=1-F(C_{(r-k+1)})\). The uniform order-statistic formula gives \(\theta\sim\mathrm{Beta}(k,r+1-k)\). Survival through \(t-1\) reweights its density by \((1-\theta)^{t-1}\), giving a \(\mathrm{Beta}(k,r+t-k)\) law. Consequently
\[
                P(T=t\mid T\ge t)=\frac{k}{r+t}\le q .
\]
Survival favors calibration samples for which a hit is less likely. The ARL is \(\E(1/\theta)=r/(k-1)\) for \(k\ge2\) and is infinite for \(k=1\). These guarantees average over the random calibration sample. Given its realized values, the hit probability \(\theta\) can exceed \(q\).

\paragraph{A local e-detector.}
More generally, choose deterministic nonnegative nonincreasing functions \(f_t\) whose averages on the rank grid satisfy
\[
           \frac{1}{r+1}\sum_{j=1}^{r+1} f_t\!\left(\frac{j}{r+1}\right)\le1 .
\]
The process \(M_t=f_t(p_t)\) is a local e-detector. Indeed, \(M_t\) is decreasing in the \(p\)-values and \(\{M_{t-1}^*<a\}\) is increasing, giving \(\E[M_t\mid M_{t-1}^*<a]\le\E M_t\le1\). Taking \(f_t(p)=\ind\{p\le q\}/q\) realizes the first-hit rule at threshold \(1/q\).

For \(r=3\) and \(q=1/2\), the local e-detector reports twice the indicator of exceeding the reference median. Its first-hit hazard is \(2/(3+t)\). Section~\ref{sec:moderate-constructions} accumulated these same values and counted the reference observations in the run length. That running sum is moderate. At threshold four it requires two exceedances, so it always survives through observation four. Its one-step false-alarm probability at the next look is
\[
      P(T_4=5\mid T_4>4)=\E\theta^2=\frac{3}{10}>\frac14 .
\]
Thus the individual reports give local control, while their running sum violates \eqref{eq:lhi}.

\end{document}